\documentclass{article}

\usepackage{PRIMEarxiv}

\usepackage[utf8]{inputenc} 
\usepackage[T1]{fontenc}    
\usepackage{hyperref}       
\usepackage{orcidlink}     
\usepackage{url}            
\usepackage{booktabs}       
\usepackage{amsfonts}       
\usepackage{nicefrac}       
\usepackage{microtype}      
\usepackage{amsmath}        
\usepackage{natbib}
\usepackage{fancyhdr}       
\usepackage{graphicx}       
\graphicspath{{media/}}     

\usepackage{amsthm}

\theoremstyle{plain}
\newtheorem{theorem}{Theorem}[section]

\newtheorem{corollary}[theorem]{Corollary}
\newtheorem{proposition}[theorem]{Proposition}

\theoremstyle{definition}
\newtheorem{definition}[theorem]{Definition}

\theoremstyle{remark}

\title{When Does the Mahalanobis Distance Determine Posterior Class Probabilities? Characterization and Decision Equivalence
}

\author{
  M. Amine Atoui  \\
  Independent Researcher \\
  \texttt{amine.atoui@gmail.com}
   \And
  Achraf Cohen \orcidlink{0000-0002-7843-4517}\\
  Department of Mathematics and Statistics, \\University of West Florida, Florida, USA\\
  \texttt{acohen@uwf.edu} \\
}

\begin{document}

\maketitle

\begin{abstract}

The Mahalanobis distance provides a scalar measure of
multivariate departure from a reference population.
However, observations with identical Mahalanobis
distances do not necessarily have identical posterior
class probabilities. This paper investigates the
conditions under which the reference Mahalanobis
distance preserves the information required for
population discrimination.

Under a general class of elliptically contoured
distributions, we establish that posterior equivalence
holds if and only if the populations share a common
location parameter and proportional scatter matrices.
We further show that equality of posterior probabilities
on a single reference ellipsoid is sufficient to
establish global posterior equivalence. An optimal
verification procedure requiring $d(d+3)/2$ exact
posterior evaluations is developed, where $d$ denotes
the dimension of the multivariate observations.
We distinguish preservation of posterior probabilities
from equivalence between distance-based and
posterior-based classification decisions and establish
necessary and sufficient conditions for their agreement.
Differences in population tail behavior may produce
posterior reversal, whereby increasingly large
Mahalanobis distances correspond to increasing
posterior probabilities of reference population
membership.
Numerical illustrations demonstrate the implications
of these results for multivariate classification
and statistical process monitoring.

\end{abstract}


\section{Introduction}
\label{sec:introduction}

The Mahalanobis distance \citep{mahalanobis1936} provides
a scalar representation of multivariate departure from a
reference population by accounting for its location and
scatter structure. Quadratic statistics based on this
distance underlie several multivariate statistical
procedures, including Hotelling's $T^2$ statistic
\citep{hotelling1931}. In statistical process monitoring,
observations are classified as unusual when their
reference distances exceed a prescribed threshold.
Probabilistic approaches to fault detection have also
incorporated quadratic statistics into probabilistic
representations \citep{atoui2015,atoui2019}.

However, a large Mahalanobis distance does not necessarily
imply a low posterior probability of membership in the
reference population. Unlike a reference-tail probability,
which depends exclusively on the reference distribution,
a posterior class probability depends on both population
distributions and their prior probabilities. Consequently,
observations with identical reference Mahalanobis distances
may have different posterior class probabilities.

This distinction motivates the central question of this
paper: under what conditions does the Mahalanobis distance
to a reference population preserve the full posterior
class probability? Equivalently, when can the posterior
probability $\eta(\mathbf{z})$ be expressed as a univariate
function of the squared reference Mahalanobis distance
$\Delta_0(\mathbf{z})$?

The geometric foundations of this problem arise from the
theory of elliptically contoured distributions
\citep{cambanis1981}, within which location and scatter
determine the geometry of density contours, while radial
density generators determine their probability structure.
The distinction between scatter shape and scale has been
formalized by \citep{paindaveine2008}. Proportional
covariance structures have also been investigated in
multivariate inference \citep{flury1986} and quadratic
discriminant analysis \citep{flury1992}.

Whereas these studies investigate statistical procedures
under specified covariance restrictions, the present work
addresses the converse problem: whether common location
and proportional scatter are necessary for posterior
equivalence based on a single reference distance.

Related approaches to classification have employed
class-specific Mahalanobis distances for posterior
probability estimation \citep{ghosh2025}. In contrast,
our objective is to characterize when a single reference
distance preserves the posterior probability throughout
the observation space.

The contributions of this paper are threefold.

First, within a class of elliptically contoured
distributions with positive, continuous, and strictly
decreasing radial density generators, we establish that
posterior constancy on a single nondegenerate reference
ellipsoid is necessary and sufficient for global posterior
equivalence. This characterization holds precisely when
the two populations share a common location parameter
and proportional scatter matrices.

Second, we construct a finite-point certificate requiring
$d(d+3)/2$ appropriately selected points on a single
reference ellipsoid. We establish that this number is
minimal among predetermined point configurations that
provide a uniform guarantee of posterior equivalence
through exact equality of posterior evaluations.
The construction exploits the structure of quadratic
polynomials restricted to a sphere, connecting the
problem to spherical polynomial interpolation
\citep{womersley2001}.

Third, we distinguish posterior equivalence from decision
equivalence. We establish necessary and sufficient
conditions under which outward Mahalanobis-distance rules
reproduce posterior threshold decisions, both at a
particular reference limit and across all reference limits.
Furthermore, we demonstrate that differences in radial
tail behavior can induce posterior reversal even when
posterior equivalence holds.

Together, these results clarify the geometric and
distributional conditions under which reference
Mahalanobis distances preserve posterior information
and support posterior-based decisions.

The remainder of the paper is organized as follows.
Section~\ref{sec:framework} introduces the statistical
framework. Section~\ref{sec:posterior_equivalence}
establishes the geometric characterization and finite-point
certificate. Section~\ref{sec:decision_equivalence}
examines decision equivalence and posterior reversal.
Section~\ref{sec:numerical} presents numerical
illustrations, followed by discussion and concluding
remarks.

\section{Statistical Framework}
\label{sec:framework}

\subsection{Elliptical Population Models}

Let $\mathbf{Z}\in\mathbb{R}^{d}$, with $d\geq 2$,
denote a multivariate observation, and let
$Y\in\{0,1\}$ indicate its population membership.
Population $0$ represents the reference population,
whereas population $1$ represents an alternative
population.

Following \cite{cambanis1981}, assume that the conditional
density of $\mathbf{Z}$ given $Y=k$ is elliptically
contoured and admits the representation

\begin{equation}
\label{eq:elliptical_density}
p_k(\mathbf{z})
=
|\boldsymbol{\Sigma}_k|^{-1/2}
g_k\{\Delta_k(\mathbf{z})\},
\qquad k\in\{0,1\},
\end{equation}

where

\begin{equation}
\label{eq:mahalanobis_distance}
\Delta_k(\mathbf{z})
=
(\mathbf{z}-\boldsymbol{\mu}_k)^\top
\boldsymbol{\Sigma}_k^{-1}
(\mathbf{z}-\boldsymbol{\mu}_k),
\end{equation}

$\boldsymbol{\mu}_k\in\mathbb{R}^{d}$ is a location
parameter, $\boldsymbol{\Sigma}_k$ is a scatter matrix,
and $g_k$ is a radial density generator.

Throughout the paper, unless otherwise stated, we impose
the following assumptions:

\begin{enumerate}
\item[(A1)] The scatter matrices
$\boldsymbol{\Sigma}_0$ and $\boldsymbol{\Sigma}_1$
are symmetric and positive definite.

\item[(A2)] The radial density generators $g_0$ and $g_1$
are positive, continuous, and strictly decreasing on
$[0,\infty)$.

\item[(A3)] The population prior probabilities
$\pi_k=P(Y=k)$ satisfy $\pi_0,\pi_1>0$ and
$\pi_0+\pi_1=1$.
\end{enumerate}

The radial density generators are normalized such that

\begin{equation}
\label{eq:generator_normalization}
\frac{\pi^{d/2}}{\Gamma(d/2)}
\int_0^\infty t^{d/2-1}g_k(t)\,dt
=1,
\qquad k\in\{0,1\}.
\end{equation}

This framework includes multivariate Gaussian and
Student-$t$ distributions, as well as finite Gaussian
scale mixtures with a common location within each
population.

Importantly, $\boldsymbol{\Sigma}_k$ denotes a scatter
matrix rather than necessarily a covariance matrix.
No moment-existence assumption is required for the
subsequent characterization. Population parameters are
treated as known throughout the theoretical development.

From a statistical perspective, posterior equivalence
corresponds to the sufficiency of the reference
Mahalanobis distance for distinguishing the two
specified population distributions. Equivalently,
population membership and the full multivariate
observation are conditionally independent given the
reference distance. This interpretation is consistent
with the likelihood-ratio characterization of
statistical sufficiency \citep{halmos1949}.

\subsection{Reference Mahalanobis Distance}

Let $D=\Delta_0(\mathbf{Z})$ denote the squared
Mahalanobis distance relative to the reference population
\citep{mahalanobis1936}.

Under the reference distribution, spherical integration
yields the cumulative distribution function

\begin{equation}
\label{eq:reference_cdf}
F_0(t)
=
P(D\leq t\mid Y=0)
=
\frac{\pi^{d/2}}{\Gamma(d/2)}
\int_0^t u^{d/2-1}g_0(u)\,du,
\qquad t\geq 0.
\end{equation}

Thus, the reference distribution of $D$ depends on the
dimension and radial density generator, but not
explicitly on the location or scatter parameters.

For a multivariate Gaussian reference population,
$D\mid Y=0\sim\chi_d^2$. For a multivariate Student-$t$
reference population with $\nu>0$ degrees of freedom
and scatter matrix $\boldsymbol{\Sigma}_0$,

\begin{equation}
\label{eq:student_distance}
\frac{D}{d}\,\bigg|\,Y=0
\sim F_{d,\nu},
\end{equation}

where $F_{d,\nu}$ denotes the Fisher--Snedecor
distribution \citep{lin1972,nadarajah2005}.

For a nominal false alarm probability
$\alpha\in(0,1)$, define the reference limit

\begin{equation}
\label{eq:reference_limit}
L_\alpha=F_0^{-1}(1-\alpha).
\end{equation}

The associated distance-based decision rule is

\begin{equation}
\label{eq:distance_rule}
\delta_{L_\alpha}(\mathbf{z})
=
\mathbb{I}\{\Delta_0(\mathbf{z})>L_\alpha\}.
\end{equation}

Since $F_0$ is continuous and strictly increasing,
this rule satisfies
$P\{\delta_{L_\alpha}(\mathbf{Z})=1\mid Y=0\}
=\alpha$.

The corresponding reference-tail probability is

\begin{equation}
\label{eq:tail_probability}
p_{\mathrm{tail}}(\mathbf{z})
=
1-F_0\{\Delta_0(\mathbf{z})\}.
\end{equation}

Unlike the posterior probability of reference population
membership, this quantity depends exclusively on the
reference distribution.

\subsection{Posterior Class Probabilities}

By Bayes' rule, the posterior probability of reference
population membership is

\begin{equation}
\label{eq:full_posterior}
\eta(\mathbf{z})
=
P(Y=0\mid\mathbf{Z}=\mathbf{z})
=
\frac{\pi_0p_0(\mathbf{z})}
{\pi_0p_0(\mathbf{z})+\pi_1p_1(\mathbf{z})}.
\end{equation}

Substituting Equation~\eqref{eq:elliptical_density}
gives the posterior log-odds

\begin{equation}
\label{eq:posterior_log_odds}
\begin{aligned}
\ell(\mathbf{z})
&=
\log\left\{
\frac{\eta(\mathbf{z})}{1-\eta(\mathbf{z})}
\right\}\\
&=
\log\left(\frac{\pi_0}{\pi_1}\right)
+
\frac{1}{2}
\log\left(
\frac{|\boldsymbol{\Sigma}_1|}
     {|\boldsymbol{\Sigma}_0|}
\right)\\
&\quad+
\log g_0\{\Delta_0(\mathbf{z})\}
-
\log g_1\{\Delta_1(\mathbf{z})\}.
\end{aligned}
\end{equation}

Consequently, $\eta(\mathbf{z})=\sigma\{\ell(\mathbf{z})\}$,
where $\sigma(u)=(1+\exp(-u))^{-1}$ denotes the
logistic function.

When only the reference distance $D$ is observed,
the relevant posterior probability is

\begin{equation}
\label{eq:distance_posterior}
\eta_D(t)
=
P(Y=0\mid D=t)
=
\frac{\pi_0q_0(t)}
{\pi_0q_0(t)+\pi_1q_1(t)},
\qquad t>0,
\end{equation}

where $q_k$ denotes the conditional density of $D$
given $Y=k$.

By the law of iterated conditional expectations,

\begin{equation}
\label{eq:conditional_expectation}
\eta_D(D)
=
\mathbb{E}\{\eta(\mathbf{Z})\mid D\}
\quad\text{almost surely}.
\end{equation}

Thus, the distance-based posterior is a conditional
average of the full posterior probabilities.

\begin{definition}[Posterior equivalence]
\label{def:posterior_equivalence}
The reference Mahalanobis distance is said to be
posterior equivalent to the full multivariate observation
if there exists a function
$h:[0,\infty)\rightarrow(0,1)$ such that

\begin{equation}
\label{eq:posterior_equivalence}
\eta(\mathbf{z})
=
h\{\Delta_0(\mathbf{z})\},
\qquad
\forall\,\mathbf{z}\in\mathbb{R}^{d}.
\end{equation}
\end{definition}

Under posterior equivalence, observations with identical
reference Mahalanobis distances have identical posterior
probabilities, and
$\eta(\mathbf{Z})=\eta_D(D)$ almost surely.

The following section establishes the necessary and
sufficient geometric conditions for this equivalence.

\section{Characterization of Posterior Equivalence}
\label{sec:posterior_equivalence}

\subsection{The Single-Ellipsoid Characterization}

For any $L>0$, define the reference ellipsoid boundary

\begin{equation}
\label{eq:reference_ellipsoid}
\mathcal{E}_L
=
\left\{
\mathbf{z}\in\mathbb{R}^{d}:
\Delta_0(\mathbf{z})=L
\right\}.
\end{equation}

Although the reference density is constant on
$\mathcal{E}_L$, the alternative density and posterior
probability need not be constant on this ellipsoid.

\begin{theorem}[Single-ellipsoid characterization]
\label{thm:single_ellipsoid}

Suppose that Assumptions (A1)--(A3) hold.
The following statements are equivalent:

\begin{enumerate}
\item[(i)] Global posterior equivalence holds; that is,
there exists a function $h:[0,\infty)\rightarrow(0,1)$
such that
$\eta(\mathbf{z})=h\{\Delta_0(\mathbf{z})\}$
for every $\mathbf{z}\in\mathbb{R}^{d}$.

\item[(ii)] There exists an $L>0$ such that
$\eta(\mathbf{z})$ is constant on $\mathcal{E}_L$.

\item[(iii)] The population location parameters coincide
and their scatter matrices are proportional:

\begin{equation}
\label{eq:geometric_conditions}
\boldsymbol{\mu}_1=\boldsymbol{\mu}_0,
\qquad
\boldsymbol{\Sigma}_1=c\boldsymbol{\Sigma}_0,
\qquad c>0.
\end{equation}

\item[(iv)] For every $L>0$, the posterior probability
$\eta(\mathbf{z})$ is constant on $\mathcal{E}_L$.

\end{enumerate}
\end{theorem}

\begin{proof}

The implications $(i)\Rightarrow(iv)\Rightarrow(ii)$
follow directly from the definitions.

To establish $(ii)\Rightarrow(iii)$, suppose that
$\eta(\mathbf{z})$ is constant on $\mathcal{E}_L$
for some $L>0$. Since $p_0(\mathbf{z})$ is constant
on $\mathcal{E}_L$, Equation~\eqref{eq:full_posterior}
implies that $p_1(\mathbf{z})$ is also constant.
The strict monotonicity of $g_1$ therefore implies
that $\Delta_1(\mathbf{z})$ is constant on
$\mathcal{E}_L$.

Let $\mathbf{S}=\boldsymbol{\Sigma}_0^{1/2}$.
Every point on $\mathcal{E}_L$ admits the representation

\begin{equation}
\label{eq:sphere_transformation}
\mathbf{z}
=
\boldsymbol{\mu}_0+\sqrt{L}\mathbf{S}\mathbf{u},
\qquad
\|\mathbf{u}\|_2=1.
\end{equation}

Define

\begin{equation}
\label{eq:transformed_parameters}
\begin{aligned}
\mathbf{A}
&=
L\mathbf{S}\boldsymbol{\Sigma}_1^{-1}\mathbf{S},\\
\mathbf{m}
&=
L^{-1/2}\mathbf{S}^{-1}
(\boldsymbol{\mu}_1-\boldsymbol{\mu}_0).
\end{aligned}
\end{equation}

The alternative squared Mahalanobis distance becomes

\begin{equation}
\label{eq:transformed_distance}
\begin{aligned}
q(\mathbf{u})
&=
\Delta_1(\mathbf{z})\\
&=
(\mathbf{u}-\mathbf{m})^\top
\mathbf{A}(\mathbf{u}-\mathbf{m})\\
&=
\mathbf{u}^\top\mathbf{A}\mathbf{u}
+\mathbf{b}^\top\mathbf{u}+a,
\end{aligned}
\end{equation}

where $\mathbf{b}=-2\mathbf{A}\mathbf{m}$ and
$a=\mathbf{m}^\top\mathbf{A}\mathbf{m}$.

By assumption, $q$ is constant on the unit sphere.
Evaluating $q$ at $\mathbf{u}$ and $-\mathbf{u}$ yields

\begin{equation}
q(\mathbf{u})-q(-\mathbf{u})
=
2\mathbf{b}^\top\mathbf{u}=0
\end{equation}

for every unit vector $\mathbf{u}$.

Consequently, $\mathbf{b}=\mathbf{0}$.
Since $\mathbf{A}$ is positive definite,
$\mathbf{m}=\mathbf{0}$, which implies
$\boldsymbol{\mu}_1=\boldsymbol{\mu}_0$.

Furthermore, $\mathbf{u}^\top\mathbf{A}\mathbf{u}$
is constant over the unit sphere. Evaluating this
quadratic form at the eigenvectors of $\mathbf{A}$
shows that all its eigenvalues are equal.
Thus, $\mathbf{A}=\lambda\mathbf{I}_d$ for some
$\lambda>0$, and

\begin{equation}
\boldsymbol{\Sigma}_1
=
\frac{L}{\lambda}\boldsymbol{\Sigma}_0.
\end{equation}

Setting $c=L/\lambda$ establishes (iii).

Finally, suppose that (iii) holds. Then
$\Delta_1(\mathbf{z})=\Delta_0(\mathbf{z})/c$
and $|\boldsymbol{\Sigma}_1|
=c^d|\boldsymbol{\Sigma}_0|$.

Substitution into Equation~\eqref{eq:full_posterior}
gives

\begin{equation}
\label{eq:radial_posterior}
h(t)
=
\frac{\pi_0g_0(t)}
{\pi_0g_0(t)+\pi_1c^{-d/2}g_1(t/c)},
\qquad t\geq 0.
\end{equation}

Hence, $\eta(\mathbf{z})=h\{\Delta_0(\mathbf{z})\}$, establishing $(iii)\Rightarrow(i)$
\nonumber
\end{proof}

Theorem~\ref{thm:single_ellipsoid} establishes that
posterior constancy on a single nondegenerate reference
ellipsoid determines global posterior equivalence.

The characterization depends on the relative geometry
of the two populations and does not require identical
radial density generators, Gaussianity, independence
of the coordinates, or existence of second moments.

\subsection{An Optimal Finite-Point Certificate}
\label{sec:finite_certificate}

The quadratic structure underlying
Theorem~\ref{thm:single_ellipsoid} permits an equivalent
characterization based on finitely many posterior
evaluations.

\begin{proposition}[Optimal finite-point certificate]
\label{prop:finite_certificate}

Suppose that Assumptions (A1)--(A3) hold and fix $L>0$.
Let $\mathbf{e}_1,\ldots,\mathbf{e}_d$ denote the
standard orthonormal basis of $\mathbb{R}^{d}$ and define

\begin{equation}
\label{eq:verification_directions}
\mathcal{U}_d
=
\{\pm\mathbf{e}_i:1\leq i\leq d\}
\cup
\left\{
\frac{\mathbf{e}_i+\mathbf{e}_j}{\sqrt{2}}:
1\leq i<j\leq d
\right\}.
\end{equation}

The corresponding verification points on
$\mathcal{E}_L$ are

\begin{equation}
\label{eq:verification_points}
\mathcal{Z}_L
=
\left\{
\boldsymbol{\mu}_0+
\sqrt{L}\boldsymbol{\Sigma}_0^{1/2}\mathbf{u}:
\mathbf{u}\in\mathcal{U}_d
\right\}.
\end{equation}

Then the following statements are equivalent:

\begin{enumerate}
\item[(i)] $\eta(\mathbf{z})$ is constant on
$\mathcal{Z}_L$.

\item[(ii)] $\eta(\mathbf{z})$ is constant on
$\mathcal{E}_L$.

\item[(iii)] Global posterior equivalence holds.
\end{enumerate}

Moreover, the cardinality

\begin{equation}
\label{eq:minimum_cardinality}
N_d
=
|\mathcal{Z}_L|
=
2d+\binom{d}{2}
=
\frac{d(d+3)}{2}
\end{equation}

is minimal among predetermined configurations of points
on $\mathcal{E}_L$ that certify global posterior
equivalence uniformly over the model class through
exact equality of the posterior evaluations.

\end{proposition}

\begin{proof}

\noindent\textit{Sufficiency.}
Suppose that $\eta$ is constant on $\mathcal{Z}_L$.
As in the proof of Theorem~\ref{thm:single_ellipsoid},
$q(\mathbf{u})$ in
Equation~\eqref{eq:transformed_distance} is constant
on $\mathcal{U}_d$. Denote this common value by $K$.

Evaluating $q$ at $\mathbf{e}_i$ and $-\mathbf{e}_i$
gives

\begin{equation}
q(\pm\mathbf{e}_i)
=
A_{ii}\pm b_i+a=K.
\end{equation}

Therefore, $\mathbf{b}=\mathbf{0}$.
Since $\mathbf{A}$ is positive definite,
$\mathbf{m}=\mathbf{0}$ and $a=0$.
It follows that $A_{ii}=K$ for every $i$.

For each $i<j$, evaluating $q$ at the mixed direction
gives

\begin{equation}
q\left(
\frac{\mathbf{e}_i+\mathbf{e}_j}{\sqrt{2}}
\right)
=
K+A_{ij}.
\end{equation}

Since this value must equal $K$, all off-diagonal
entries vanish. Hence, $\mathbf{A}=K\mathbf{I}_d$.

The geometric conditions of
Theorem~\ref{thm:single_ellipsoid} follow, establishing
global posterior equivalence. The reverse implications
are immediate.

\medskip
\noindent\textit{Minimality.}
Consider any predetermined configuration of
$1\leq n<N_d$ points on $\mathcal{E}_L$, corresponding
to unit vectors $\mathbf{u}_1,\ldots,\mathbf{u}_n$
under Equation~\eqref{eq:sphere_transformation}.

Define the vector space of functions on the unit sphere

\begin{equation}
\label{eq:quadratic_space}
\mathcal{V}
=
\left\{
v(\mathbf{u})
=
\mathbf{u}^\top\mathbf{B}\mathbf{u}
+
\boldsymbol{\beta}^\top\mathbf{u}:
\mathbf{B}=\mathbf{B}^\top,\,
\operatorname{tr}(\mathbf{B})=0,\,
\boldsymbol{\beta}\in\mathbb{R}^{d}
\right\}.
\end{equation}

The representation is injective: if $v$ vanishes
identically on the unit sphere, evaluation at antipodal
points implies $\boldsymbol{\beta}=\mathbf{0}$,
and evaluation at the eigenvectors of $\mathbf{B}$
then implies $\mathbf{B}=\mathbf{0}$.

Consequently,

\begin{equation}
\dim(\mathcal{V})
=
\frac{d(d+1)}{2}-1+d
=
N_d-1.
\end{equation}

Equality of $v$ at the selected directions imposes
at most $n-1$ homogeneous linear constraints:

\begin{equation}
v(\mathbf{u}_i)-v(\mathbf{u}_1)=0,
\qquad i=2,\ldots,n.
\end{equation}

Since $n-1<N_d-1$, there exists a nonzero
$v\in\mathcal{V}$ satisfying these constraints.
Furthermore, $v$ cannot be constant on the entire
unit sphere, because constancy would imply
$\boldsymbol{\beta}=\mathbf{0}$ and
$\mathbf{B}=\lambda\mathbf{I}_d$, with
$\operatorname{tr}(\mathbf{B})=0$ forcing
$\lambda=0$.

For a sufficiently small $\varepsilon>0$, define

\begin{equation}
\begin{aligned}
\mathbf{A}_{\varepsilon}
&=\mathbf{I}_d+\varepsilon\mathbf{B},\\
\mathbf{b}_{\varepsilon}
&=\varepsilon\boldsymbol{\beta},\\
\mathbf{m}_{\varepsilon}
&=-\frac{1}{2}
\mathbf{A}_{\varepsilon}^{-1}
\mathbf{b}_{\varepsilon}.
\end{aligned}
\end{equation}

The matrix $\mathbf{A}_{\varepsilon}$ is positive
definite, and the corresponding quadratic form satisfies

\begin{equation}
\begin{aligned}
q_{\varepsilon}(\mathbf{u})
&=
(\mathbf{u}-\mathbf{m}_{\varepsilon})^\top
\mathbf{A}_{\varepsilon}
(\mathbf{u}-\mathbf{m}_{\varepsilon})\\
&=
1+\varepsilon v(\mathbf{u})
+
\mathbf{m}_{\varepsilon}^\top
\mathbf{A}_{\varepsilon}
\mathbf{m}_{\varepsilon},
\end{aligned}
\end{equation}

for every unit vector $\mathbf{u}$.

Thus, $q_{\varepsilon}$ is constant at the $n$
selected directions but not on the entire unit sphere.

This quadratic form corresponds to valid alternative
population parameters

\begin{equation}
\begin{aligned}
\boldsymbol{\Sigma}_1
&=
L\mathbf{S}\mathbf{A}_{\varepsilon}^{-1}
\mathbf{S},\\
\boldsymbol{\mu}_1
&=
\boldsymbol{\mu}_0+
\sqrt{L}\mathbf{S}\mathbf{m}_{\varepsilon}.
\end{aligned}
\end{equation}

For any admissible alternative radial density generator,
the resulting posterior probabilities agree at the
selected points but are not constant on
$\mathcal{E}_L$.

Therefore, fewer than $N_d$ predetermined evaluations
cannot provide a uniform equality-based certificate
of global posterior equivalence.
\end{proof}

The cardinality $N_d$ coincides with the dimension
of the space of polynomials of degree at most two
restricted to the unit sphere, connecting the proposed
certificate to spherical polynomial interpolation
\citep{womersley2001}.

The certificate concerns exact population-level
posterior evaluations. It does not constitute a
statistical test of posterior equivalence when
population parameters or posterior probabilities
are estimated from finite samples.

\subsection{Radial Posterior Representation}
\label{sec:radial_posterior}

Under the geometric conditions of
Theorem~\ref{thm:single_ellipsoid},
Equation~\eqref{eq:radial_posterior} admits the
equivalent representation

\begin{equation}
\label{eq:radial_logistic}
h(t)=\sigma\{C+G(t)\},
\qquad t\geq 0,
\end{equation}

where

\begin{equation}
\label{eq:radial_constant}
C
=
\log\left(\frac{\pi_0}{\pi_1}\right)
+
\frac{d}{2}\log c
\end{equation}

and

\begin{equation}
\label{eq:radial_log_ratio}
G(t)
=
\log g_0(t)-\log g_1(t/c).
\end{equation}

Because the logistic function is strictly increasing,
$h$ and $G$ induce the same ordering of reference
distances.

This representation separates the geometric conditions
for posterior equivalence from the distributional
conditions governing posterior ordering. In particular,
posterior equivalence alone does not imply that larger
reference distances correspond to smaller posterior
probabilities of reference population membership.

The following section examines the additional conditions
required for decision equivalence.

\section{Decision Equivalence}
\label{sec:decision_equivalence}

Posterior equivalence establishes whether the reference
Mahalanobis distance preserves posterior class probabilities.
However, it does not guarantee that thresholding the
distance and thresholding the posterior probability
produce identical decisions.

For a reference limit $L>0$ and a posterior threshold
$\tau\in(0,1)$, consider the respective decision rules

\begin{equation}
\label{eq:decision_rules}
\begin{aligned}
\delta_L(\mathbf{z})
&=
\mathbb{I}\{\Delta_0(\mathbf{z})>L\},\\
\delta_\tau^P(\mathbf{z})
&=
\mathbb{I}\{\eta(\mathbf{z})<\tau\}.
\end{aligned}
\end{equation}

Under both rules, a decision value of one denotes
assignment to the alternative population, while equality
at the threshold is assigned to the reference population.

\begin{definition}[Decision equivalence]
\label{def:decision_equivalence}

The distance-based rule $\delta_L$ and the posterior-based
rule $\delta_\tau^P$ are decision equivalent if

\begin{equation}
\label{eq:decision_equivalence}
\delta_L(\mathbf{z})
=
\delta_\tau^P(\mathbf{z}),
\qquad
\forall\,\mathbf{z}\in\mathbb{R}^{d}.
\end{equation}

\end{definition}

\begin{theorem}[Characterization of decision equivalence]
\label{thm:decision_equivalence}

Suppose that Assumptions (A1)--(A3) hold.

\begin{enumerate}

\item[(i)] For a fixed $L>0$, decision equivalence holds
for some $\tau\in(0,1)$ if and only if

\[
\boldsymbol{\mu}_1=\boldsymbol{\mu}_0,
\qquad
\boldsymbol{\Sigma}_1=c\boldsymbol{\Sigma}_0,
\qquad c>0,
\]

and the radial log-density ratio satisfies

\begin{equation}
\label{eq:decision_separation}
\begin{cases}
G(t)\geq G(L), & 0\leq t\leq L,\\
G(t)<G(L), & t>L.
\end{cases}
\end{equation}

In this case, the posterior threshold is uniquely
determined by

\begin{equation}
\label{eq:posterior_threshold}
\tau=h(L)=\sigma\{C+G(L)\}.
\end{equation}

\item[(ii)] Decision equivalence holds for every
reference limit $L>0$, with a corresponding posterior
threshold $\tau_L$, if and only if the geometric
conditions of Theorem~\ref{thm:single_ellipsoid} hold
and $G$ is strictly decreasing on $[0,\infty)$.

\end{enumerate}
\end{theorem}

\begin{proof}

\noindent\textit{Part (i).}
Suppose that decision equivalence holds for some
$L>0$ and $\tau\in(0,1)$.

For any $\mathbf{z}\in\mathcal{E}_L$,
$\delta_L(\mathbf{z})=0$, implying
$\eta(\mathbf{z})\geq\tau$.

Now consider the sequence

\begin{equation}
\mathbf{z}_n
=
\boldsymbol{\mu}_0+
\left(1+\frac{1}{n}\right)
(\mathbf{z}-\boldsymbol{\mu}_0).
\end{equation}

Since
$\Delta_0(\mathbf{z}_n)=(1+1/n)^2L>L$,
decision equivalence implies
$\eta(\mathbf{z}_n)<\tau$.

By continuity of $\eta$ and
$\mathbf{z}_n\rightarrow\mathbf{z}$, it follows that
$\eta(\mathbf{z})\leq\tau$. Consequently,

\begin{equation}
\label{eq:boundary_posterior}
\eta(\mathbf{z})=\tau,
\qquad \mathbf{z}\in\mathcal{E}_L.
\end{equation}

Theorem~\ref{thm:single_ellipsoid} therefore implies
common location and proportional scatter.

Under these geometric conditions,

\[
\eta(\mathbf{z})
=
h\{\Delta_0(\mathbf{z})\}
=
\sigma\{C+G(\Delta_0(\mathbf{z}))\}.
\]

Because $\Delta_0$ attains every value in $[0,\infty)$,
decision equivalence is equivalent to

\[
h(t)\geq h(L)\quad\text{for }t\leq L,
\qquad
h(t)<h(L)\quad\text{for }t>L.
\]

Strict monotonicity of the logistic function establishes
Equation~\eqref{eq:decision_separation}.

Conversely, if the geometric conditions and
Equation~\eqref{eq:decision_separation} hold,
setting $\tau=h(L)$ yields identical decisions for
every $\mathbf{z}\in\mathbb{R}^{d}$.
Uniqueness of $\tau$ follows from
Equation~\eqref{eq:boundary_posterior}.

\medskip
\noindent\textit{Part (ii).}
If the geometric conditions hold and $G$ is strictly
decreasing, Equation~\eqref{eq:decision_separation}
holds for every $L>0$.

Conversely, suppose that decision equivalence holds
for every $L>0$. Part (i) establishes the geometric
conditions. For arbitrary $0<s<t$, taking $L=s$ gives
$G(t)<G(s)$.

For $s=0$, choose any $r\in(0,t)$. Part (i) gives
$G(t)<G(r)\leq G(0)$. Thus, $G$ is strictly decreasing
on $[0,\infty)$.

\end{proof}

Theorem~\ref{thm:decision_equivalence} distinguishes
agreement at a particular reference limit from agreement
at every reference limit. Global monotonicity is not
necessary for decision equivalence at a fixed limit;
the separation condition in
Equation~\eqref{eq:decision_separation} suffices.

\subsection{Implications for Likelihood-Ratio Decisions}
\label{sec:likelihood_ratio}

Let

\begin{equation}
\Lambda(\mathbf{z})
=
\frac{p_1(\mathbf{z})}{p_0(\mathbf{z})}
\end{equation}

denote the likelihood ratio between the alternative
and reference populations.

By Equation~\eqref{eq:full_posterior}, the posterior
threshold rule can be expressed as

\begin{equation}
\label{eq:likelihood_ratio_rule}
\delta_\tau^P(\mathbf{z})
=
\mathbb{I}
\left\{
\Lambda(\mathbf{z})
>
\frac{\pi_0(1-\tau)}{\pi_1\tau}
\right\}.
\end{equation}

\begin{corollary}[Most powerful distance-based decision]
\label{cor:most_powerful}

Suppose that the geometric conditions of
Theorem~\ref{thm:single_ellipsoid} hold.
For $\alpha\in(0,1)$, let
$L_\alpha=F_0^{-1}(1-\alpha)$.

If Equation~\eqref{eq:decision_separation} holds at
$L=L_\alpha$, then the distance-based rule
$\delta_{L_\alpha}$ is a most powerful level-$\alpha$
test of the simple hypotheses

\begin{equation}
H_0:\mathbf{Z}\sim P_0
\qquad\text{against}\qquad
H_1:\mathbf{Z}\sim P_1.
\end{equation}

\end{corollary}

\begin{proof}
By Theorem~\ref{thm:decision_equivalence},
$\delta_{L_\alpha}$ is equivalent to the posterior
threshold rule with $\tau=h(L_\alpha)$ and,
by Equation~\eqref{eq:likelihood_ratio_rule},
to a likelihood-ratio test.

Since the reference limit is calibrated such that

\[
P\{\Delta_0(\mathbf{Z})>L_\alpha\mid Y=0\}
=\alpha,
\]

the result follows from the Neyman--Pearson lemma
\citep{neyman1933}.
\end{proof}

This result concerns individual observations under
known population models. It does not establish sequential
optimality or account for parameter estimation.

\subsection{Gaussian Reference and Alternative Populations}
\label{sec:gaussian_case}

Consider two Gaussian populations with common location
and proportional covariance matrices:

\begin{equation}
\begin{aligned}
\mathbf{Z}\mid Y=0
&\sim N_d(\boldsymbol{\mu}_0,\boldsymbol{\Sigma}_0),\\
\mathbf{Z}\mid Y=1
&\sim N_d(\boldsymbol{\mu}_0,c\boldsymbol{\Sigma}_0),
\qquad c>0.
\end{aligned}
\end{equation}

Since the Gaussian radial density generator is
$g(t)=(2\pi)^{-d/2}\exp(-t/2)$,
the radial log-density ratio becomes

\begin{equation}
\label{eq:gaussian_radial_ratio}
G(t)
=
-\frac{1}{2}
\left(1-\frac{1}{c}\right)t.
\end{equation}

Three cases follow immediately from
Theorem~\ref{thm:decision_equivalence}:

\begin{enumerate}

\item If $c>1$, then $G$ is strictly decreasing,
and decision equivalence holds for every positive
reference limit.

\item If $c=1$, the population densities are identical,
and $h(t)=\pi_0$ for every $t\geq0$. No constant
posterior threshold reproduces a nondegenerate outward
distance-based decision rule.

\item If $0<c<1$, then $G$ is strictly increasing,
and decision equivalence fails at every finite positive
outward reference limit.

\end{enumerate}

Thus, even under Gaussianity, posterior equivalence
does not necessarily imply decision equivalence.

\subsection{Tail Dominance and Posterior Reversal}
\label{sec:posterior_reversal}

Differences in radial tail behavior may cause posterior
probabilities to increase at sufficiently large reference
distances, even when posterior equivalence holds.

\begin{proposition}[Tail dominance and posterior reversal]
\label{prop:tail_dominance}

Suppose that Assumptions (A1)--(A3) and the geometric
conditions of Theorem~\ref{thm:single_ellipsoid} hold.

If

\begin{equation}
\label{eq:tail_dominance}
\lim_{t\rightarrow\infty}
\frac{g_0(t)}{g_1(t/c)}
=
\infty,
\end{equation}

then:

\begin{enumerate}

\item[(i)] $\displaystyle
\lim_{t\rightarrow\infty}h(t)=1$.

\item[(ii)] Decision equivalence fails at every finite
positive outward reference limit.

\item[(iii)] If $G$ is additionally strictly convex
on $[0,\infty)$ and there exists $t_0>0$ such that
$G(t_0)<G(0)$, then $h$ possesses a unique global
minimum at some $t^\star>0$, is strictly decreasing
on $[0,t^\star]$, and is strictly increasing on
$[t^\star,\infty)$.

\end{enumerate}
\end{proposition}

\begin{proof}

Equation~\eqref{eq:tail_dominance} implies
$G(t)\rightarrow\infty$.
Since $h(t)=\sigma\{C+G(t)\}$, it follows that
$h(t)\rightarrow1$, establishing (i).

For any finite $L>0$, there exists $t>L$ such that
$G(t)>G(L)$, violating
Equation~\eqref{eq:decision_separation}.
This establishes (ii).

For part (iii), continuity of $G$ and its divergence
to infinity guarantee the existence of a global
minimum. Strict convexity ensures uniqueness, while
$G(t_0)<G(0)$ implies that the minimizer satisfies
$t^\star>0$.

Strict convexity further implies that $G$ decreases
strictly before $t^\star$ and increases strictly
afterward. The posterior function $h$ inherits these
properties through the strictly increasing logistic
transformation.

\end{proof}

We refer to the transition from decreasing to increasing
reference posterior probabilities as \emph{posterior
reversal}. The following corollary provides an explicit
example.

\begin{corollary}[Student-$t$ reference population]
\label{cor:student_reversal}

Consider a multivariate Student-$t$ reference population
and a Gaussian alternative population:

\begin{equation}
\begin{aligned}
\mathbf{Z}\mid Y=0
&\sim t_{\nu,d}
(\boldsymbol{\mu}_0,\boldsymbol{\Sigma}_0),
\qquad \nu>0,\\
\mathbf{Z}\mid Y=1
&\sim N_d
(\boldsymbol{\mu}_0,c\boldsymbol{\Sigma}_0),
\qquad c>0.
\end{aligned}
\end{equation}

Then posterior equivalence holds, but decision equivalence
fails at every finite positive outward reference limit.

Furthermore, if $c>\nu/(\nu+d)$, the radial posterior
function has a unique global minimum at

\begin{equation}
\label{eq:student_posterior_minimum}
t^\star=c(\nu+d)-\nu.
\end{equation}

If $c\leq\nu/(\nu+d)$, then $h$ is strictly increasing
on $[0,\infty)$.

\end{corollary}

\begin{proof}

Using the Student-$t$ and Gaussian density generators
\citep{lin1972,nadarajah2005}, the radial log-density
ratio is

\begin{equation}
\label{eq:student_radial_ratio}
G(t)
=
K+\frac{t}{2c}
-\frac{\nu+d}{2}
\log\left(1+\frac{t}{\nu}\right),
\end{equation}

where $K$ is constant with respect to $t$.

Since the linear term dominates the logarithmic term
as $t\rightarrow\infty$, we obtain
$G(t)\rightarrow\infty$. Hence,
Proposition~\ref{prop:tail_dominance} establishes the
failure of outward decision equivalence.

Differentiating gives

\begin{equation}
\begin{aligned}
G'(t)
&=
\frac{1}{2c}
-
\frac{\nu+d}{2(\nu+t)},\\
G''(t)
&=
\frac{\nu+d}{2(\nu+t)^2}>0.
\end{aligned}
\end{equation}

The stationary point satisfies
$t^\star=c(\nu+d)-\nu$, which is positive if and
only if $c>\nu/(\nu+d)$.

Strict convexity establishes that this point is the
unique global minimizer. Otherwise, $G$ is strictly
increasing on $[0,\infty)$. The corresponding
properties of $h$ follow from the strict monotonicity
of the logistic function.

\end{proof}

These results demonstrate that geometric compatibility
alone is insufficient to justify the conventional
interpretation of large Mahalanobis distances as
evidence against the reference population.

\section{Numerical Illustrations}
\label{sec:numerical}

Two numerical examples illustrate the geometric
characterization, finite-point certificate, and decision
equivalence results. All posterior probabilities are
evaluated directly under fully specified population
models, without Monte Carlo sampling or parameter
estimation.

\subsection{Geometric Characterization and
Finite-Point Verification}
\label{sec:numerical_geometry}

Consider a bivariate Gaussian reference population

\begin{equation}
\mathbf{Z}\mid Y=0
\sim N_2(\mathbf{0},\mathbf{I}_2).
\end{equation}

Three alternative populations are considered:

\begin{equation}
\label{eq:numerical_scenarios}
\begin{aligned}
\text{Scenario A:}\quad
\mathbf{Z}\mid Y=1
&\sim N_2(\mathbf{0},2\mathbf{I}_2),\\
\text{Scenario B:}\quad
\mathbf{Z}\mid Y=1
&\sim N_2
\left(
\begin{pmatrix}
1\\0
\end{pmatrix},
\mathbf{I}_2
\right),\\
\text{Scenario C:}\quad
\mathbf{Z}\mid Y=1
&\sim N_2
\left(
\mathbf{0},
\begin{pmatrix}
4/3 & -2/3\\
-2/3 & 4/3
\end{pmatrix}
\right).
\end{aligned}
\end{equation}

Equal prior probabilities, $\pi_0=\pi_1=0.5$, are
assumed throughout.

Scenario A satisfies the common-location and
proportional-scatter conditions of
Theorem~\ref{thm:single_ellipsoid}.
Scenarios B and C violate the common-location and
proportional-scatter conditions, respectively.

For the reference ellipsoid $\mathcal{E}_4$,
Proposition~\ref{prop:finite_certificate} requires
$N_2=5$ verification points:

\begin{equation}
\label{eq:numerical_verification_points}
\begin{aligned}
\mathcal{Z}_4
=
\big\{&
(2,0)^\top,\,(-2,0)^\top,\,
(0,2)^\top,\,(0,-2)^\top,\\
&(\sqrt{2},\sqrt{2})^\top
\big\}.
\end{aligned}
\end{equation}

\begin{figure}[!htbp]
\centering
\includegraphics[width=\linewidth]{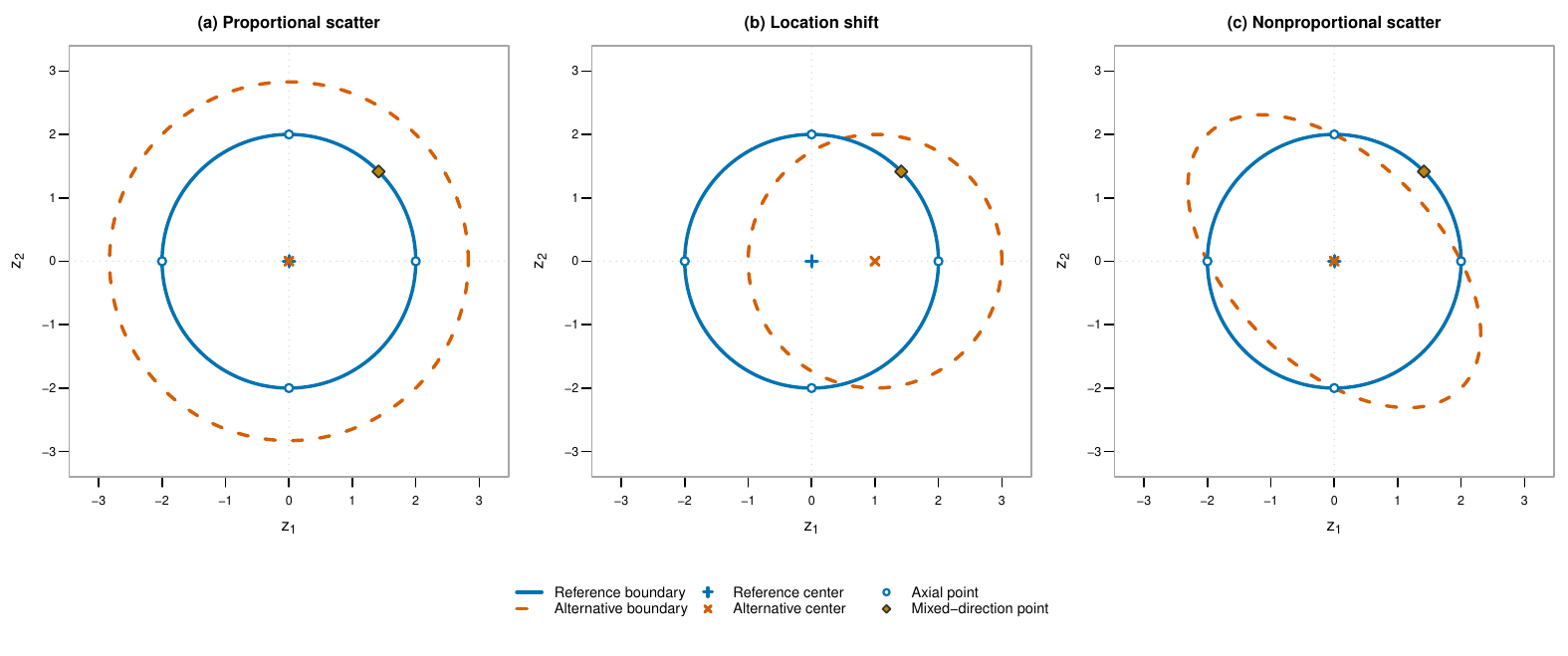}
\caption{
Geometric configurations of the reference and alternative
Gaussian populations under proportional scatter (A),
location perturbation (B), and nonproportional scatter (C).
The curves represent population-specific squared
Mahalanobis contours at level $4$.
Markers identify the five verification points on the
reference ellipsoid $\mathcal{E}_4$.
}
\label{fig:population_geometry}
\end{figure}

Figure~\ref{fig:population_geometry} displays the
population-specific Mahalanobis contours and the five
verification points.

Table~\ref{tab:finite_certificate} reports the exact
population posterior probabilities at these points,
rounded to four decimal places.

\begin{table}[!htbp]
\centering
\caption{
Reference posterior probabilities at the five
verification points on $\mathcal{E}_4$.
}
\label{tab:finite_certificate}

\begin{tabular}{lccc}
\hline
Verification point
& Scenario A
& Scenario B
& Scenario C\\
\hline
$(2,0)^\top$
& 0.4239 & 0.1824 & 0.5359\\
$(-2,0)^\top$
& 0.4239 & 0.9241 & 0.5359\\
$(0,2)^\top$
& 0.4239 & 0.6225 & 0.5359\\
$(0,-2)^\top$
& 0.4239 & 0.6225 & 0.5359\\
$(\sqrt{2},\sqrt{2})^\top$
& 0.4239 & 0.2861 & 0.7584\\
\hline
\end{tabular}
\end{table}

Under Scenario A, posterior equality at all five
verification points certifies global posterior
equivalence.

Under Scenario B, posterior probabilities differ at
opposite axial points, revealing the departure from
common location.

Scenario C demonstrates the necessity of evaluating
mixed directions. Indeed, its alternative squared
Mahalanobis distance is

\begin{equation}
\Delta_1(\mathbf{z})
=
z_1^2+z_2^2+z_1z_2.
\end{equation}

Although $\Delta_1(\mathbf{z})=4$ at the four axial
verification points,
$\Delta_1(\sqrt{2},\sqrt{2})=6$.
Consequently, equality at the axial points alone
does not establish posterior equivalence.

To examine directional variation over the entire
reference ellipsoid, parameterize $\mathcal{E}_4$ by

\begin{equation}
\mathbf{z}(\theta)
=
2
\begin{pmatrix}
\cos\theta\\
\sin\theta
\end{pmatrix},
\qquad 0\leq\theta\leq2\pi.
\end{equation}

The corresponding posterior probabilities are

\begin{equation}
\label{eq:angular_posteriors}
\begin{aligned}
\eta_A\{\mathbf{z}(\theta)\}
&=
\sigma(\log 2-1),\\
\eta_B\{\mathbf{z}(\theta)\}
&=
\sigma\left(\frac{1}{2}-2\cos\theta\right),\\
\eta_C\{\mathbf{z}(\theta)\}
&=
\sigma\left(
-\frac{1}{2}\log\frac{3}{4}
+\sin(2\theta)
\right).
\end{aligned}
\end{equation}

\begin{figure}[!htbp]
\centering
\includegraphics[width=\linewidth]{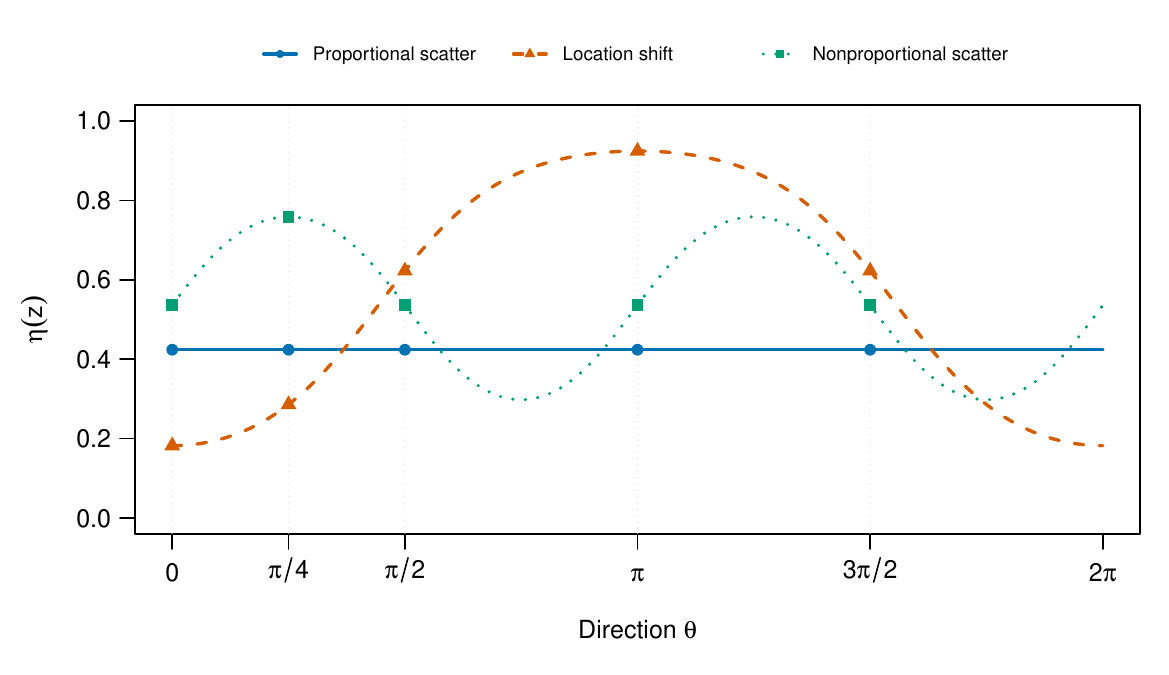}
\caption{
Reference posterior probabilities along
$\mathcal{E}_4$, parameterized by the angular
direction $\theta$.
The squared reference Mahalanobis distance remains
constant at $4$.
Markers identify the five directions used in the
optimal finite-point certificate.
}
\label{fig:angular_posterior}
\end{figure}

Figure~\ref{fig:angular_posterior} distinguishes
the directional effects of location and scatter.
The location perturbation introduces a linear
directional component, whereas nonproportional scatter
introduces a quadratic directional component.
Both mechanisms violate posterior equivalence.

\subsection{Nonmonotonicity and Decision Equivalence}
\label{sec:numerical_decision}

Consider two configurations satisfying the geometric
conditions of Theorem~\ref{thm:single_ellipsoid},
but exhibiting different radial posterior behavior.

\medskip
\noindent\textit{Scenario D: Gaussian reference and
Student-$t$ alternative.}

Consider

\begin{equation}
\begin{aligned}
\mathbf{Z}\mid Y=0
&\sim N_2(\mathbf{0},\mathbf{I}_2),\\
\mathbf{Z}\mid Y=1
&\sim t_{5,2}(\mathbf{0},\mathbf{I}_2).
\end{aligned}
\end{equation}

Under equal prior probabilities, the radial posterior
function is

\begin{equation}
\label{eq:posterior_scenario_d}
h_D(t)
=
\sigma\left\{
-\frac{t}{2}
+
\frac{7}{2}\log\left(1+\frac{t}{5}\right)
\right\}.
\end{equation}

Differentiation establishes that $h_D$ is strictly
increasing on $[0,2]$ and strictly decreasing on
$[2,\infty)$.

Consider the reference limits corresponding to nominal
false alarm probabilities of $0.50$ and $0.05$:

\begin{equation}
\begin{aligned}
L_{0.50}
&=F_{\chi_2^2}^{-1}(0.50)=1.3863,\\
L_{0.05}
&=F_{\chi_2^2}^{-1}(0.95)=5.9915.
\end{aligned}
\end{equation}

At the first limit,
$h_D(L_{0.50})=0.5407>h_D(0)=0.5$.
Consequently, the separation condition in
Theorem~\ref{thm:decision_equivalence} fails.

At the second limit,
$h_D(L_{0.05})=0.4406<h_D(0)$.
Since $L_{0.05}>2$ and $h_D$ is strictly decreasing
beyond its maximum, the separation condition holds.

Thus, decision equivalence holds at $L_{0.05}$ but
not at $L_{0.50}$, despite the absence of global
monotonicity.

\medskip
\noindent\textit{Scenario E: Student-$t$ reference
and Gaussian alternative.}

Consider

\begin{equation}
\begin{aligned}
\mathbf{Z}\mid Y=0
&\sim t_{5,2}(\mathbf{0},\mathbf{I}_2),\\
\mathbf{Z}\mid Y=1
&\sim N_2(\mathbf{0},2\mathbf{I}_2).
\end{aligned}
\end{equation}

Under equal prior probabilities, the radial posterior
function is

\begin{equation}
\label{eq:posterior_scenario_e}
h_E(t)
=
\sigma\left\{
\log 2+\frac{t}{4}
-\frac{7}{2}\log\left(1+\frac{t}{5}\right)
\right\}.
\end{equation}

Corollary~\ref{cor:student_reversal} establishes
that this function has a unique global minimum at
$t^\star=2(5+2)-5=9$.

The posterior probability initially decreases from
$h_E(0)=0.6667$ to $h_E(9)=0.3406$, then increases
toward one.

Using Equation~\eqref{eq:student_distance}, the
reference limit for $\alpha=0.05$ is

\begin{equation}
L_{0.05}
=
2F_{2,5}^{-1}(0.95)
=
11.5723,
\end{equation}

with corresponding posterior threshold
$\tau=h_E(L_{0.05})=0.3526$.

Consider an observation with squared reference distance
$t=30$. The distance-based rule assigns this observation
to the alternative population because $30>L_{0.05}$.
In contrast, the posterior-based rule assigns it to the
reference population because $h_E(30)=0.7994>\tau$.

More generally, since $h_E(t)\rightarrow1$ as
$t\rightarrow\infty$,
Proposition~\ref{prop:tail_dominance} establishes
that decision equivalence cannot hold at any finite
positive outward reference limit.

\begin{figure}[!htbp]
\centering
\includegraphics[width=\linewidth]{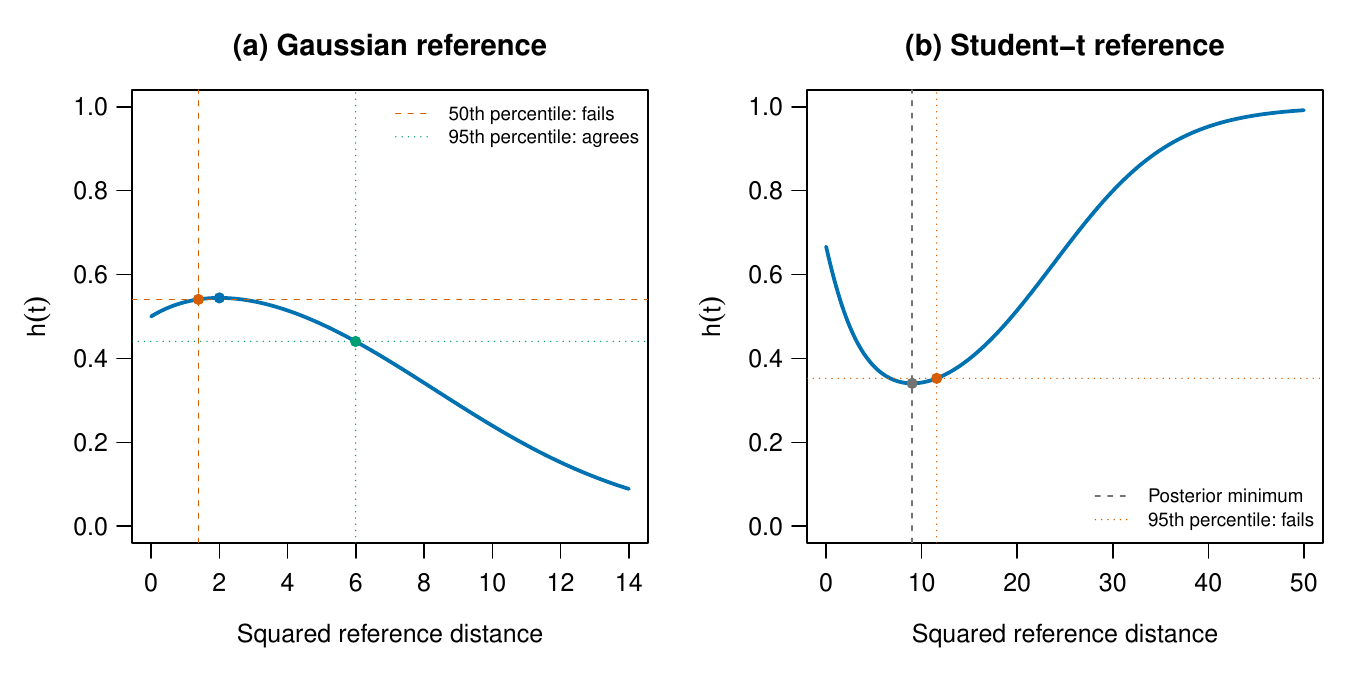}
\caption{
Nonmonotone radial posterior probabilities under
geometrically compatible population configurations.
Panel (a) illustrates decision equivalence at selected
reference limits under a Gaussian reference population.
Panel (b) illustrates posterior reversal and failure
of outward decision equivalence under a Student-$t$
reference population.
}
\label{fig:posterior_reversal}
\end{figure}

Figure~\ref{fig:posterior_reversal} demonstrates that
posterior equivalence may coexist with either
limit-specific decision equivalence or failure of
decision equivalence at every finite positive
reference limit.

These examples distinguish the geometric conditions
required for posterior equivalence from the radial
distributional conditions required for conventional
outward Mahalanobis-distance decisions.

\section{Discussion and Conclusion}
\label{sec:discussion}

This paper establishes a geometric characterization of
the conditions under which the Mahalanobis distance to
a reference population preserves posterior class
probabilities within a class of elliptically contoured
distributions.

The principal finding is that posterior constancy on a
single nondegenerate reference ellipsoid is sufficient
to establish global posterior equivalence. This property
holds precisely when the populations share a common
location parameter and proportional scatter matrices.
Notably, the characterization does not require identical
radial density generators, Gaussianity, independence
of the coordinates, or existence of second moments.

The optimal finite-point certificate provides a
constructive extension of this result. Rather than
requiring posterior evaluations over an entire
ellipsoid, global posterior equivalence can be
established through exact equality at $d(d+3)/2$
appropriately selected points. The minimality result
demonstrates that this number cannot be reduced within
the class of predetermined equality-based certificates
considered in this paper.

An important statistical implication is the distinction
between posterior equivalence and decision equivalence.
While posterior equivalence is determined by the
relative geometry of the populations, decision
equivalence additionally depends on their radial
density profiles. Therefore, preserving posterior
information through a scalar distance does not
necessarily justify an outward distance-based
decision rule.

This distinction is particularly relevant to multivariate
statistical monitoring. A reference distance can be
calibrated to achieve a specified false alarm probability
without necessarily reproducing posterior-based
decisions. Under the conditions established in
Theorem~\ref{thm:decision_equivalence}, the distance-based
rule also inherits the most powerful testing property
of the likelihood-ratio rule for simple hypotheses.
However, differences in tail behavior may invalidate
this correspondence. The posterior reversal phenomenon
demonstrates that observations at increasingly large
reference distances may become increasingly indicative
of reference population membership.

Several limitations should be acknowledged. First, the
principal characterization relies on elliptical
population models with positive, continuous, and
strictly decreasing radial density generators.
The conclusion does not extend automatically to
arbitrary multivariate distributions.

Second, the theoretical development assumes known
population parameters. The finite-point certificate
is a deterministic population-level characterization,
rather than a statistical test based on estimated
posterior probabilities.

Third, the decision equivalence results concern
individual observations. Their implications for
sequential monitoring, including run-length
performance and parameter estimation uncertainty,
require separate investigation.

Future research may examine approximate posterior
equivalence, quantify the posterior information lost
when the geometric conditions are violated, and develop
statistical procedures for assessing these departures
from finite samples.

In conclusion, the results establish the conditions
under which a single reference Mahalanobis distance
preserves posterior class probabilities and supports
posterior-equivalent decisions. They provide a
theoretical foundation for distinguishing geometric
deviation, probabilistic classification, and statistical
decision-making in multivariate settings.

\appendix

\appendix

\section{Contaminated Gaussian Reference Population}
\label{app:contaminated_gaussian}

Consider a contaminated Gaussian reference population
\citep{punzo2016} of the form

\begin{equation}
P_0
=
(1-\varepsilon)
N_d(\boldsymbol{\mu}_0,\boldsymbol{\Sigma}_0)
+
\varepsilon
N_d(\boldsymbol{\mu}_0,k\boldsymbol{\Sigma}_0),
\end{equation}

where $\varepsilon\in(0,1)$ and $k>1$.
The alternative population is

\begin{equation}
P_1
=
N_d(\boldsymbol{\mu}_0,c\boldsymbol{\Sigma}_0),
\qquad c>0.
\end{equation}

The two populations satisfy the geometric conditions
of Theorem~\ref{thm:single_ellipsoid}. Consequently,
posterior equivalence holds.

\begin{proposition}[Contaminated Gaussian reference]
\label{prop:contaminated_gaussian}

Under the population models specified above, the radial
log-density ratio $G$ is strictly convex.

\begin{enumerate}

\item[(i)] If $c\geq k$, then $h$ is strictly decreasing,
and decision equivalence holds at every positive
reference limit.

\item[(ii)] If $0<c\leq1$, then $h$ is strictly increasing,
and decision equivalence fails at every finite positive
outward reference limit.

\item[(iii)] If $1<c<k$, define

\begin{equation}
\rho
=
\frac{(1-\varepsilon)k^{d/2+1}(c-1)}
{\varepsilon(k-c)}.
\end{equation}

If $\rho>1$, the posterior function exhibits posterior
reversal with a unique global minimum at

\begin{equation}
t^\star
=
\frac{2k}{k-1}\log\rho.
\end{equation}

If $\rho\leq1$, then $h$ is strictly increasing.

In either case, decision equivalence fails at every
finite positive outward reference limit.

\end{enumerate}
\end{proposition}

\begin{proof}

Up to an additive constant, the radial log-density
ratio is

\begin{equation}
G(t)
=
\log\left\{
(1-\varepsilon)e^{-t/2}
+
\varepsilon k^{-d/2}e^{-t/(2k)}
\right\}
+
\frac{t}{2c}.
\end{equation}

Define

\begin{equation}
w(t)
=
\frac{(1-\varepsilon)e^{-t/2}}
{(1-\varepsilon)e^{-t/2}
+\varepsilon k^{-d/2}e^{-t/(2k)}}.
\end{equation}

Differentiation yields

\begin{equation}
\begin{aligned}
G'(t)
&=
\frac{1}{2c}
-\frac{1}{2k}
-\frac{k-1}{2k}w(t),\\
G''(t)
&=
\left(\frac{k-1}{2k}\right)^2
w(t)\{1-w(t)\}>0.
\end{aligned}
\end{equation}

Since $0<w(t)<1$, it follows that $G'(t)<0$
when $c\geq k$, and $G'(t)>0$ when $c\leq1$.
This establishes (i) and (ii).

For $1<c<k$, solving $G'(t)=0$ gives

\begin{equation}
\frac{w(t)}{1-w(t)}
=
\frac{k-c}{k(c-1)}.
\end{equation}

Using the definition of $w(t)$, we obtain the
stationary point

\begin{equation}
t^\star
=
\frac{2k}{k-1}
\log\left\{
\frac{(1-\varepsilon)k^{d/2+1}(c-1)}
{\varepsilon(k-c)}
\right\}.
\end{equation}

This stationary point is positive if and only if
$\rho>1$, in which case strict convexity establishes
a unique global minimum. Otherwise, $G$ is strictly
increasing on $[0,\infty)$.

Finally, for $1<c<k$,

\begin{equation}
G(t)
=
\frac{t}{2}
\left(\frac{1}{c}-\frac{1}{k}\right)
+O(1)
\longrightarrow\infty.
\end{equation}

Proposition~\ref{prop:tail_dominance} therefore
establishes the remaining decision equivalence
statements.
\end{proof}

This example demonstrates that posterior reversal can
arise even when both populations are constructed
exclusively from Gaussian components.

\section{Exact Logistic Representation}
\label{app:logistic_representation}

Under the geometric conditions of
Theorem~\ref{thm:single_ellipsoid}, the posterior
probability satisfies

\begin{equation}
\eta(\mathbf{z})
=
\sigma\{C+G(\Delta_0(\mathbf{z}))\}.
\end{equation}

The following proposition characterizes when the
posterior log-odds are affine in the squared reference
Mahalanobis distance.

\begin{proposition}[Exact logistic representation]
\label{prop:logistic_representation}

Suppose that Assumptions (A1)--(A3) and the geometric
conditions of Theorem~\ref{thm:single_ellipsoid} hold.

The posterior admits the representation

\begin{equation}
\eta(\mathbf{z})
=
\sigma\{a+b\Delta_0(\mathbf{z})\},
\end{equation}

for constants $a,b\in\mathbb{R}$ if and only if
$G$ is affine on $[0,\infty)$.

Moreover, define

\begin{equation}
r_0
=
\inf_{0\leq s<t}
\frac{\log g_0(s)-\log g_0(t)}{t-s}.
\end{equation}

For any fixed $c>0$, an admissible alternative radial
density generator producing a strictly negative
logistic slope exists if and only if $r_0>0$.

Every slope $b\in(-r_0,0)$ is attainable when $r_0>0$,
and every slope $b\geq0$ is attainable for any
admissible reference generator.

\end{proposition}

\begin{proof}

Since $\sigma$ is injective, the proposed representation
holds if and only if $G(t)=a-C+bt$. Equivalently,

\begin{equation}
\label{eq:alternative_logistic_generator}
g_1(u)
=
K_b g_0(cu)e^{-bcu},
\end{equation}

where $K_b>0$ is a normalizing constant.

Strict monotonicity of $g_1$ is equivalent to

\begin{equation}
\frac{\log g_0(s)-\log g_0(t)}{t-s}>-b,
\qquad 0\leq s<t.
\end{equation}

For $b\geq0$, this follows from strict monotonicity
of $g_0$, while radial integrability follows from
$e^{-bcu}\leq1$.

For $b<0$, strict monotonicity holds whenever
$b>-r_0$ and fails whenever $b<-r_0$.

Furthermore, by the definition of $r_0$,

\[
g_0(t)\leq g_0(0)e^{-r_0t}.
\]

Consequently,

\begin{equation}
g_1(u)
\leq
K_b g_0(0)e^{-c(r_0+b)u},
\end{equation}

which establishes radial integrability for $b>-r_0$.

Hence, an admissible strictly negative slope exists
if and only if $r_0>0$.

Admissibility at the boundary $b=-r_0$ depends
on the strict monotonicity and radial integrability
of Equation~\eqref{eq:alternative_logistic_generator}.
\end{proof}

For a Gaussian reference generator,
$\log g_0(t)=K-t/2$, giving $r_0=1/2$.
Thus, strictly negative logistic slopes are attainable
for $-1/2<b<0$.

In contrast, for a Student-$t$ reference generator,

\begin{equation}
-\frac{d}{dt}\log g_0(t)
=
\frac{\nu+d}{2(\nu+t)}
\longrightarrow0.
\end{equation}

Therefore, $r_0=0$, and no admissible elliptical
alternative under the geometric conditions of
Theorem~\ref{thm:single_ellipsoid} produces an exact
logistic posterior with a strictly negative slope.

This result concerns exact population-level
representation and does not preclude logistic
approximations.

\section{A Counterexample Outside the Elliptical Family}
\label{app:nonelliptical}

Consider a bivariate standard Gaussian reference density

\begin{equation}
p_0(\mathbf{z})
=
\frac{1}{2\pi}
\exp\left\{-\frac{\Delta_0(\mathbf{z})}{2}\right\},
\end{equation}

where $\Delta_0(\mathbf{z})=\mathbf{z}^\top\mathbf{z}$.

Let $\psi:\mathbb{R}^{2}\rightarrow[0,\infty)$ be a
smooth function supported within
$\{\mathbf{z}:\Delta_0(\mathbf{z})<2\}$
and nonconstant on $\mathcal{E}_1$.

Define the alternative density

\begin{equation}
p_1(\mathbf{z})
=
Kp_0(\mathbf{z})
\exp\left\{
\frac{\Delta_0(\mathbf{z})}{4}
-\psi(\mathbf{z})
\right\},
\end{equation}

where $K>0$ is a normalizing constant.

Since $\psi$ is nonnegative, the density is integrable.
The posterior log-odds satisfy

\begin{equation}
\ell(\mathbf{z})
=
\log\left(\frac{\pi_0}{K\pi_1}\right)
-
\frac{\Delta_0(\mathbf{z})}{4}
+
\psi(\mathbf{z}).
\end{equation}

Because $\psi$ is nonconstant on $\mathcal{E}_1$,
global posterior equivalence does not hold.

However, $\psi(\mathbf{z})=0$ whenever
$\Delta_0(\mathbf{z})\geq2$. In particular,
the posterior probability is constant on
$\mathcal{E}_4$.

Furthermore, setting

\begin{equation}
\tau
=
\sigma\left\{
\log\left(\frac{\pi_0}{K\pi_1}\right)-1
\right\}
\end{equation}

gives

\begin{equation}
\{\mathbf{z}:\eta(\mathbf{z})<\tau\}
=
\{\mathbf{z}:\Delta_0(\mathbf{z})>4\}.
\end{equation}

Indeed, when $\Delta_0(\mathbf{z})\leq4$,
nonnegativity of $\psi$ implies
$\eta(\mathbf{z})\geq\tau$.
When $\Delta_0(\mathbf{z})>4$, $\psi(\mathbf{z})=0$
and $\eta(\mathbf{z})<\tau$.

Thus, outside the specified elliptical model class,
posterior constancy on a single reference ellipsoid
does not imply global posterior equivalence.
Similarly, decision equivalence at a fixed reference
limit may hold in the absence of global posterior
equivalence.

\bibliographystyle{unsrt}  
\bibliography{references}

\end{document}